\pdfoutput=1
\documentclass[a4paper,11pt]{article}
\usepackage{jheppub}
\usepackage[T1]{fontenc}
\usepackage{lmodern}
\usepackage{microtype}
\usepackage{booktabs}
\usepackage{slashed}
\usepackage{xcolor}
\usepackage{pgfplots}
\pgfplotsset{compat=1.18}
\newcommand{\tr}{\operatorname{tr}}
\newcommand{\Q}{\mathcal{Q}}
\newcommand{\U}{\mathcal{U}}
\newcommand{\ket}[1]{|#1\rangle}
\definecolor{cA}{RGB}{0,90,160}
\definecolor{cB}{RGB}{200,85,0}

\title{Supersymmetric QCD$_2$ with massless quarks in the Veneziano limit}
\author[a,b]{Wenrong Sun}
\affiliation[a]{Department of Physics, Brown University, Providence, Rhode Island 02912, USA}
\affiliation[b]{Moduli Science Limited, Central, Hong Kong}
\emailAdd{wenrongsun@moduliscience.com}

\abstract{Two-dimensional $SU(N)$ gauge theory with an adjoint Majorana fermion of mass $m$ and massless quarks has a supersymmetric massive spectrum at $m^2=m_s^2=g^2(N+N_f)/2\pi$. We compute this spectrum at large $N$ for any fixed ratio $\kappa=N_f/N$, by light-cone quantization in a basis of color currents that keeps supersymmetry exact at finite resolution. In the planar limit two blocks of the color current algebra, mesons and gluinoballs, determine all massive states other than baryons. The mass of the lightest gluinoball drops discontinuously, by a factor of $2.25$, to the mass of the lightest meson when an infinitesimal fraction of quarks is added. It then rises toward the two-meson threshold, which it approaches from below as $\kappa\to\infty$. In this limit we derive $M_1^2=(g^2N/2\pi)[\kappa+1+4\pi/(3\sqrt3)+O(1/\kappa)]$ for the meson and the leading binding term $4M_1^2-M_0^2\simeq(g^2N/2\pi)\,16\pi^2/\kappa$ for the gluinoball. Near the supersymmetric mass every isolated multiplet splits by $M_F^2-M_B^2=\pm(m^2-m_s^2)M/m_s$ for every $\kappa$, with corrections of third order in $m^2-m_s^2$. This extends a result of Boorstein and Kutasov for $\kappa=0$. For $m\geq m_s$ the leading binding term does not depend on $m$, and our central estimates for the ratio $M_0/M_1$ of the lightest bosons differ by at most about $0.3\%$ between $m=m_s$ and $m\to\infty$ for all $\kappa>0$ that we computed.}

\keywords{Field Theories in Lower Dimensions, 1/N Expansion, Supersymmetric Gauge Theory, Nonperturbative Effects}

\begin{document}
\maketitle
\flushbottom

\section{Introduction}

Gauge theories in two dimensions are a testing ground for confinement and screening. The 't~Hooft model~\cite{tHooft:1974pnl} is solvable at large $N$ but contains no dynamical adjoint degrees of freedom. Adjoint QCD$_2$, the $SU(N)$ theory of one Majorana fermion $\psi$ in the adjoint representation~\cite{Kutasov:1993gq,Bhanot:1993xp}, has such degrees of freedom and shows a rich vacuum structure~\cite{Komargodski:2020mxz}. It is supersymmetric at the adjoint mass $m^2=g^2N/2\pi$~\cite{Kutasov:1993gq,Boorstein:1993nd,Dempsey:2022uie}, where the fundamental string tension is nonzero~\cite{Dempsey:2024alw,Klebanov:2025mbu}. At $m=0$ the theory screens~\cite{Gross:1995bp}.

Popov showed that supersymmetry survives when massless fermions in any representation are added, provided that $m$ is shifted~\cite{Popov:2022vud}. The supercurrent was constructed in ref.~\cite{Klebanov:2025mbu}, which also discusses the infrared sector of the massless matter. The massive spectrum depends on that matter only through the level $k$ of its color current algebra and the representations of the current-algebra primaries~\cite{Kutasov:1994xq}. For $N_f$ massless quarks in the fundamental representation, $k=N_f$ and
\begin{equation}
 m^2=\frac{g^2(N+N_f)}{2\pi}.
 \label{eq:susymass}
\end{equation}
At large $N$ with $N_f$ fixed the shift disappears. A test of eq.~\eqref{eq:susymass} with quarks therefore needs $N_f\sim N$, which ref.~\cite{Popov:2022vud} pointed out as hard to implement.

In this paper we solve the theory numerically in the Veneziano limit~\cite{Veneziano:1976wm}, $N\to\infty$ with $\kappa=k/N$ fixed. We replace the quark fields by their color currents, as was done for massless QCD$_2$ in refs.~\cite{Armoni:1995tf,Armoni:1998ny,Trittmann:2000uj,Armoni:2000uw,Trittmann:2001dk,Abrashkin:2004in}, and keep the adjoint fermion as a field. Without $\psi$, refs.~\cite{Trittmann:2000uj,Trittmann:2001dk} computed the spectrum as a function of $N_f/N$, ref.~\cite{Armoni:2000uw} obtained the lightest gluinoball from an equation for two currents, and ref.~\cite{Engelhardt:2001me} computed the first corrections in $N_f/N$ to the 't~Hooft model. The planar action of the supercharge in this basis is given in closed form and depends on $\kappa$ linearly. The members $\kappa=0$ and $\kappa=1$ are adjoint QCD$_2$ and the fully supersymmetric model with two adjoint fermions, one of them massless~\cite{Klebanov:2025mbu}. A numerical study of the model with $\kappa=1$ was begun in ref.~\cite{McDonald:2021}. To our knowledge, neither its masses nor those of the theory with $\psi$ at other $\kappa>0$ have been published.

The same basis describes the theory at any adjoint mass. For adjoint QCD$_2$, Boorstein and Kutasov derived a universal mass splitting near the supersymmetric point, with corrections only at third order~\cite{Boorstein:1993nd}. We extend this relation to all $\kappa$, where it holds at every finite resolution, and follow the lightest multiplets from small $m$ to the limit in which $\psi$ decouples. For $m\geq m_s$ the ratio of the masses of the lightest gluinoball and meson depends only weakly on $m$. We show that its leading behavior at large $\kappa$ does not depend on $m$.

Section~\ref{sec:model} defines the model and its current-algebra blocks, section~\ref{sec:method} the method. Section~\ref{sec:spectrum} gives the supersymmetric spectrum, section~\ref{sec:large} the expansion at large $\kappa$, and section~\ref{sec:mass} the dependence on the adjoint mass. The planar rules, the derivations and the numerical checks are in the appendices.

\section{Model and blocks}
\label{sec:model}

The action is
\begin{equation}
 S=\int d^2x\,\tr\Big({-}\frac{1}{2g^2}F_{\alpha\beta}F^{\alpha\beta}+i\bar\psi\slashed{D}\psi-m\bar\psi\psi\Big)+S_{\rm matter},
\end{equation}
where $S_{\rm matter}$ describes massless fermions whose color currents have level $k$. We use
\begin{equation}
 \U=\frac{g^2N}{2\pi},\qquad \mu=\frac{m^2}{\U},\qquad \kappa=\frac kN ,
\end{equation}
so that eq.~\eqref{eq:susymass} reads $\mu=1+\kappa$. In light-cone quantization with periodic $\psi$ and compact $x^-$, the modes $\psi_{ij}(n)$ and $J_{ij}(n)$ carry integer momentum and obey
\begin{align}
 \{\psi_{ij}(n),\psi_{rs}(m)\}&=\delta_{n+m}\delta_{is}\delta_{jr},\nonumber\\
 [J_{ij}(n),J_{rs}(m)]&=\delta_{jr}J_{is}(n+m)-\delta_{is}J_{rj}(n+m)+k\,n\,\delta_{n+m}\delta_{is}\delta_{jr}
 \label{eq:km}
\end{align}
up to terms that enforce tracelessness and are subleading in $1/N$. Negative modes create. The zero mode of $\psi$ is dropped. With $J^{\rm tot}_{ij}=J_{ij}+\sum\psi_{il}\psi_{lj}$ and
\begin{equation}
 \Q=\frac{1}{\sqrt N}\sum_{n\neq0}\frac1n\,\psi_{ij}(n)\,J^{\rm tot}_{ji}(-n)=-\Q^\dagger ,
 \label{eq:Q}
\end{equation}
the mass operator in a sector of total momentum $K$ is
\begin{equation}
 M^2=-\U\,K\,\Q^2 .
 \label{eq:M2}
\end{equation}
Bosons and fermions are degenerate at every $K$, as in other supersymmetric discretizations built from a supercharge~\cite{Matsumura:1995kw}. We write $P=-\Q^2$ for the light-cone energy, so that $M^2=\U KP$. The integer $K$ sets the resolution, and the continuum limit is $K\to\infty$. For any adjoint mass the light-cone energy is
\begin{equation}
 P(\mu)=\sum_{n>0}\Big(\frac\mu n+\frac1{n^2}\Big)\psi_{ij}(-n)\psi_{ji}(n)+\frac1N\sum_{n>0}\frac1{n^2}J^{\rm tot}_{ij}(-n)J^{\rm tot}_{ji}(n),
 \label{eq:Pmu}
\end{equation}
with $M^2=\U KP(\mu)$. At $\mu=1+\kappa$ it equals $-\Q^2$ (appendix~\ref{app:susy}). The term $1/n^2$ in the first sum is present because $\psi(0)$ is dropped. Its contribution to $M^2$ vanishes for $K\to\infty$.

The Hilbert space splits into blocks, each built by acting with $\psi$ and $J$ on one primary of the current algebra of the massless matter. At large $N$ two of them are elementary. We describe them with $N_f=\kappa N$ quarks $q_f$.

\paragraph{Gluinoballs.} The primary is the vacuum. The states are closed strings $\tr X_1X_2\cdots X_L\ket0$, where each letter $X$ is $\psi(-m)$ or $J(-m)$ with $m\geq1$.

\paragraph{Mesons.} The primary is a quark pair $q_f$, $\bar q_{f'}$ of different flavor, each with the lowest momentum $\frac12$. The states are open strings $\bar q_{f'} X_1\cdots X_L\,q_f\ket0$. For adjoint matter $\chi$ the same block is realized by $\tr X_1\cdots X_L\,\chi(-\frac12)\ket0$. We write $h$ for the momentum of the primary, which is $1$ for two quarks and $\frac12$ for $\chi$. The two realizations have the same $P$, and the difference in $K$ has no effect as $K\to\infty$.

A block of higher order has a primary with $p\geq2$ quark pairs of different flavors, and its color string is cut $p$ times by quark lines. At leading order in $1/N$ no interaction connects the segments, so
\begin{equation}
 P=\sum_{a=1}^{p}P_{\rm meson}^{(a)},\qquad K=\sum_{a=1}^{p}K_a .
 \label{eq:additive}
\end{equation}
For fundamental matter eq.~\eqref{eq:additive} describes $p$ noninteracting mesons. For adjoint matter the same values appear for single-trace states, with $p$ insertions of $\chi$. The argument is that of ref.~\cite{Dempsey:2021xpf} for massless adjoint QCD$_2$. It extends to every $\mu$ because $P(\mu)$ acts on the massless matter only through its currents, and the letters on the two sides of an insertion do not interact in the planar limit. Mesons and gluinoballs therefore determine all massive planar states other than baryons. A block with $p\geq2$ gives a continuum that starts at $p^2M_1^2$, where $M_1$ is the mass of the lightest meson.

\section{Method}
\label{sec:method}

In the planar limit $\Q$ maps a word to a sum of words by changing neighboring letters. Appendix~\ref{app:rules} lists all rules. Three features matter. The letters $J$ do not commute, so a word fixes an operator order and moving a letter to its place produces shorter words. The words are not orthogonal. The parameter $\kappa$ enters only through the central term of eq.~\eqref{eq:km}, which turns a string of currents into a single $\psi$.

We diagonalize $P$ with a two-sided Lanczos iteration for the pair $(v,\mathcal Nv)$, where $\mathcal N$ is the Gram matrix. Since $P^{\rm T}\mathcal N=\mathcal NP$, the iteration needs $\mathcal N$ only for the start vector. We take a combination of words without currents, for which $\mathcal N$ is diagonal. Comparison with complete spectra at small $K$ shows that this start vector reaches all levels used below. The fermionic sector is sufficient by supersymmetry. We reach $K=14$ for gluinoballs and $K=13+\frac12$ for mesons, where the fermionic sector has $5\times10^5$ states. Charge conjugation $C$ reverses a word. Relative to the convention in which $C=+1$ for the lightest state of each block, we determine $C$ from the overlap with the start vector.

Continuum values follow from fits in powers of $1/K$ (appendix~\ref{app:checks}). The quoted errors are half the spread between fits and are not statistical.

\section{Spectrum at the supersymmetric point}
\label{sec:spectrum}

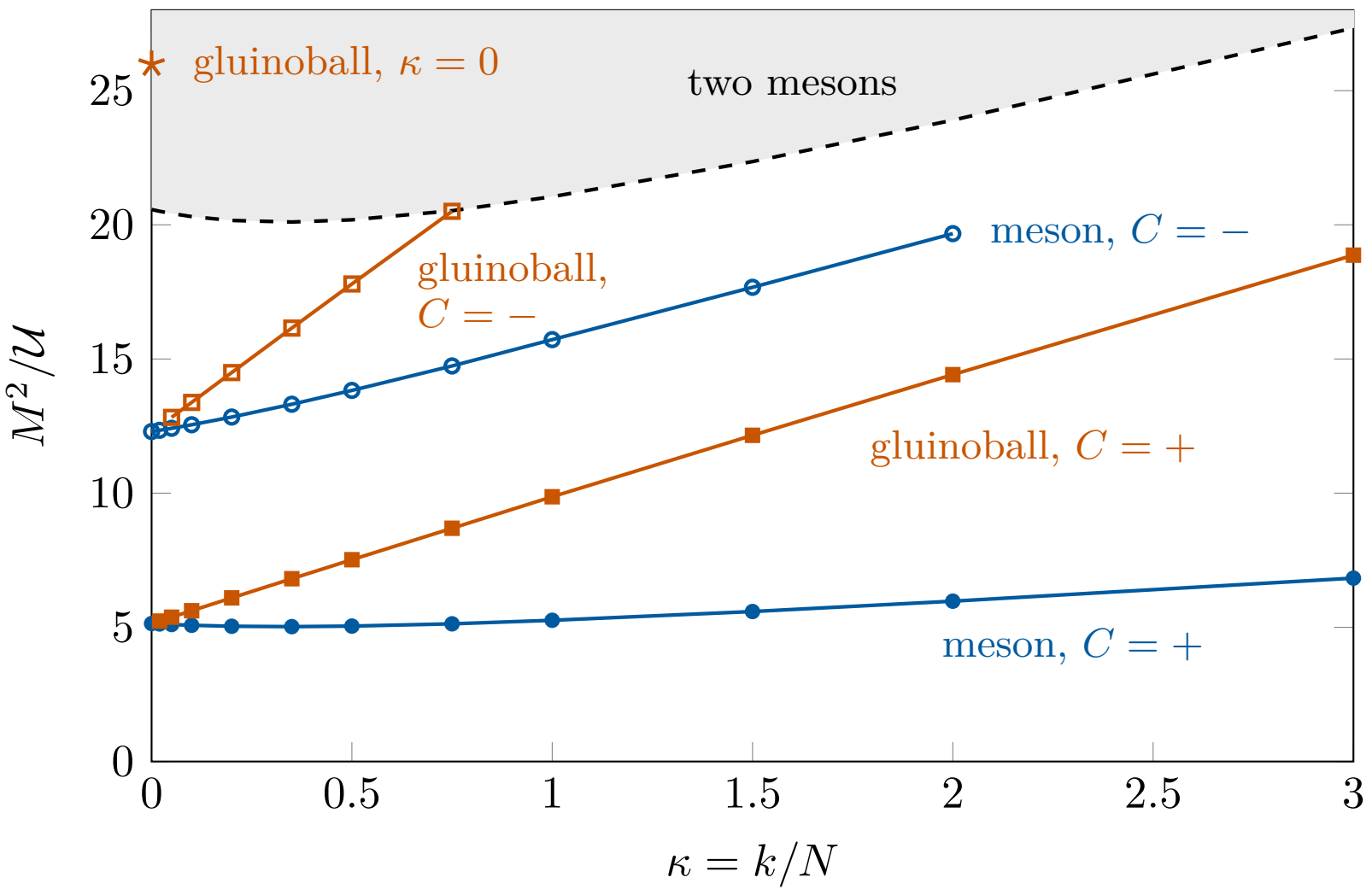
\begin{figure}
\centering
\begin{tikzpicture}
\begin{axis}[width=.72\textwidth,height=7.4cm,xlabel={$\kappa=k/N$},ylabel={$M^2/\U$},xmin=0,xmax=3,ymin=0,ymax=28,tick label style={font=\small},label style={font=\small}]
\addplot[draw=none,fill=black!8,forget plot] table[x=k,y=m]{dat/thr.dat} |- (axis cs:0,28) -- cycle;
\addplot[black,dashed,thick] table[x=k,y=m]{dat/thr.dat};
\addplot[cA,thick,mark=*,mark size=1.3pt] table[x=k,y=m]{dat/mesE.dat};
\addplot[cA,thick,mark=o,mark size=1.5pt] table[x=k,y=m]{dat/mesO.dat};
\addplot[cB,thick,mark=square*,mark size=1.3pt] table[x=k,y=m]{dat/gluE.dat};
\addplot[cB,thick,mark=square,mark size=1.5pt] table[x=k,y=m]{dat/gluO.dat};
\addplot[only marks,mark=star,cB,mark size=3pt,thick] coordinates {(0,25.99)};
\node[font=\footnotesize,anchor=south] at (axis cs:1.6,24.2) {two mesons};
\node[font=\footnotesize,cA,anchor=north] at (axis cs:2.3,5.6) {meson, $C=+$};
\node[font=\footnotesize,cA,anchor=west] at (axis cs:2.05,19.7) {meson, $C=-$};
\node[font=\footnotesize,cB,anchor=north west] at (axis cs:1.75,13.0) {gluinoball, $C=+$};
\node[font=\footnotesize,cB,anchor=north west,align=left] at (axis cs:0.62,19.6) {gluinoball,\\[-2pt]$C=-$};
\node[font=\footnotesize,cB,anchor=west] at (axis cs:0.06,26.0) {gluinoball, $\kappa=0$};
\end{axis}
\end{tikzpicture}
\caption{Lightest mesons and gluinoballs at the supersymmetric point. The star is the lightest gluinoball without quarks. The shaded region is the two-meson continuum. Lines connect the points.}
\label{fig:spectrum}
\end{figure}

Table~\ref{tab:spectrum} and figure~\ref{fig:spectrum} show the masses. At $\kappa=1$, the model with two adjoint fermions, the three lightest supermultiplets have $M/(g\sqrt N)=0.915$, $1.253$ and $1.582$.

\begin{table}
\centering
\caption{Squared masses in units of $\U=g^2N/2\pi$ at the supersymmetric point $\mu=1+\kappa$. Each entry is a degenerate boson--fermion pair. $M_1$ and $M_0$ are the masses of the lightest meson and gluinoball. Only the lightest level of each $C$ is listed. A dash marks a level that is not resolved, or a $C$-odd gluinoball above the two-meson threshold $4M_1^2$. The physical mass is $M/(g\sqrt N)=\sqrt{M^2/(2\pi\,\U)}$.}
\label{tab:spectrum}
\small\begin{tabular}{lcccccc}
\toprule
& \multicolumn{2}{c}{meson} & \multicolumn{2}{c}{gluinoball} & & \\ \cmidrule(lr){2-3}\cmidrule(lr){4-5}
$\kappa$ & $C=+$, $M_1^2$ & $C=-$ & $C=+$, $M_0^2$ & $C=-$ & $4M_1^2$ & $M_0/M_1$\\ \midrule
0 & 5.142(34) & 12.30(15) & 25.99(12) & -- & 20.57 & 2.248 \\
0.02 & 5.126(32) & 12.34(14) & 5.234(16) & -- & 20.51 & 1.010 \\
0.05 & 5.105(28) & 12.42(13) & 5.378(16) & 12.824(89) & 20.42 & 1.026 \\
0.1 & 5.077(23) & 12.55(11) & 5.619(16) & 13.382(87) & 20.31 & 1.052 \\
0.2 & 5.041(18) & 12.836(78) & 6.098(15) & 14.494(82) & 20.16 & 1.100 \\
0.35 & 5.026(12) & 13.313(59) & 6.812(14) & 16.152(75) & 20.10 & 1.164 \\
0.5 & 5.046(8) & 13.829(46) & 7.520(13) & 17.796(68) & 20.19 & 1.221 \\
0.75 & 5.131(5) & 14.741(32) & 8.692(14) & 20.504(67) & 20.52 & 1.302 \\
1 & 5.262(8) & 15.722(55) & 9.866(24) & -- & 21.05 & 1.369 \\
1.5 & 5.589(6) & 17.672(52) & 12.156(24) & -- & 22.36 & 1.475 \\
2 & 5.975(5) & 19.67(14) & 14.417(23) & -- & 23.90 & 1.553 \\
3 & 6.834(3) & -- & 18.870(19) & -- & 27.33 & 1.662 \\
5 & 8.694(1) & -- & 27.586(33) & -- & 34.78 & 1.781 \\
10 & 13.568(2) & -- & 48.782(32) & -- & 54.27 & 1.896 \\
20 & 23.497(4) & -- & 90.074(38) & -- & 93.99 & 1.958 \\
50 & 53.451(7) & -- & 211.618(53) & -- & 213.80 & 1.990 \\
\bottomrule
\end{tabular}
\end{table}

\subsection{Mesons}
\label{sec:mes}

At $\kappa=0$ the quarks are quenched and $M_1^2=5.14(3)\,\U$. Dynamical quarks first lower the mass. It has a shallow minimum, $M_1^2\simeq5.03\,\U$, near $\kappa=0.34$ and then grows with the mass that the matter induces for the gauge field. Without $\psi$ the mass of the lightest meson also has a minimum as a function of $N_f/N$~\cite{Trittmann:2001dk}. The meson block has further $C=+$ levels below $4M_1^2$. The first of them has $M^2=17.0(2)\,\U$ at $\kappa=0$ and $19.3(4)\,\U$ at $\kappa=1$.

\subsection{Gluinoballs near \texorpdfstring{$\kappa=0$}{kappa = 0}}
\label{sec:zero}

Without quarks the lightest gluinoball has $M^2=25.99(12)\,\U$, in agreement with the known value $25.9\,\U$~\cite{Bhanot:1993xp}. For $\kappa\to0^+$ the lightest gluinoball has the meson mass instead. The reason is a string with one adjacent group of currents. Its norm is proportional to $\kappa$, because it contains one closed quark loop, and its normalized states are those of a string cut once by a quark--antiquark pair. Every meson level at $\kappa=0$ is therefore a gluinoball level in the limit, at every resolution,
\begin{equation}
 \operatorname{Spec}P_{\rm meson}(K,0)\subset\lim_{\kappa\to0^+}\operatorname{Spec}P_{\rm gluinoball}(K,\kappa),
 \label{eq:limit}
\end{equation}
where $\operatorname{Spec}$ denotes the set of eigenvalues and $K$ includes the momentum of the two quarks. Without $\psi$ the corresponding degeneracy for $N_f/N\to0$ was found in ref.~\cite{Trittmann:2001dk}. The remaining levels are the gluinoballs without quarks and, from strings with several groups of currents, sums of meson energies as in eq.~\eqref{eq:additive}. In the continuum limit they start at $4M_1^2$, so the lightest gluinoball becomes degenerate with the lightest meson. The mass $M_0$ thus drops discontinuously by a factor $2.25$ when a vanishing fraction of quarks is added. The former lightest state lies above the two-meson threshold. The amplitude for turning a $\psi$ into a normalized current is of order $\sqrt\kappa$, so this state can decay as soon as $\kappa>0$.

\subsection{Thresholds}
\label{sec:thr}

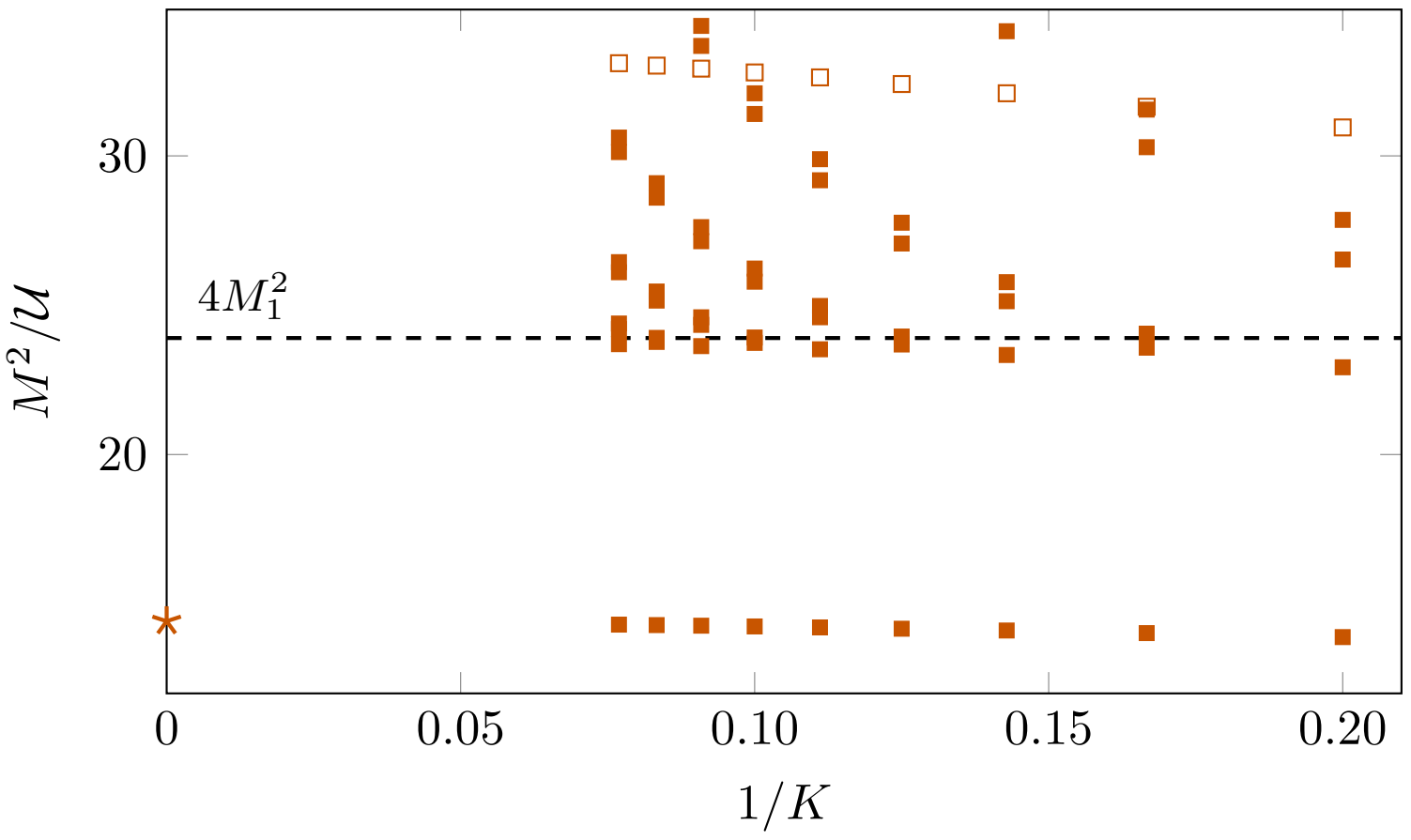
\begin{figure}
\centering
\begin{tikzpicture}
\begin{axis}[width=.68\textwidth,height=6.4cm,xlabel={$1/K$},ylabel={$M^2/\U$},xmin=0,xmax=0.21,ymin=12,ymax=34.9,tick label style={font=\small},label style={font=\small},xtick={0,0.05,0.1,0.15,0.2},xticklabels={0,0.05,0.10,0.15,0.20}]
\addplot[black,dashed,thick,domain=0:0.21]{23.900};
\addplot[only marks,mark=square*,mark size=1.4pt,cB] table[x=x,y=m]{dat/lev2.dat};
\addplot[only marks,mark=square,mark size=1.6pt,cB] table[x=x,y=m]{dat/lev2o.dat};
\addplot[only marks,mark=star,mark size=3pt,thick,cB] coordinates {(0,14.417)};
\node[font=\footnotesize,anchor=south west] at (axis cs:0.002,23.9) {$4M_1^2$};
\end{axis}
\end{tikzpicture}
\caption{Levels of the gluinoball block at $\kappa=2$ against the inverse resolution, with $C=+$ (filled) and $C=-$ (open). The star is the extrapolated $M_0^2$. The dashed line is the two-meson threshold.}
\label{fig:threshold}
\end{figure}

The ratio $M_0/M_1$ increases from $1$ at $\kappa\to0^+$ toward $2$ at large $\kappa$, so the lightest gluinoball lies below the two-meson threshold. The $C$-odd gluinoball starts at the mass of the $C$-odd meson, rises almost linearly with $\kappa$ and meets the threshold at $\kappa=0.75(1)$. At $\kappa=2$ the next levels of the gluinoball block accumulate at $4M_1^2$ (figure~\ref{fig:threshold}), although eq.~\eqref{eq:additive} does not apply to this block. The two-meson continuum therefore appears in the gluinoball block itself, as was observed for massless adjoint QCD$_2$~\cite{Gross:1997mx,Dempsey:2021xpf}. It is a signature of screening of color strings by the massless matter.

\section{Large \texorpdfstring{$\kappa$}{kappa}}
\label{sec:large}

At large $\kappa$ the central term in eq.~\eqref{eq:km} dominates. The currents become free bosons $a(n)=J(n)/\sqrt{kn}$ of mass$^2$ $\kappa\,\U$, the result known for QCD$_2$ with many massless flavors~\cite{Armoni:1995tf,Armoni:1998ny}. At leading order they are degenerate with $\psi$ and form one massive adjoint supermultiplet. Its interactions are suppressed by $1/\kappa$, so the lightest meson contains one multiplet and the lightest gluinoball contains two.

\subsection{The lightest meson}
\label{sec:lmes}

At second order in the cubic vertex, the infrared-singular terms cancel between the direct and the two-letter contributions (appendix~\ref{app:large}). At finite resolution, with $h$ the momentum of the primary,
\begin{equation}
 \frac{M_1^2}{\U}=(K_0+h)\bigg[\frac{\kappa}{K_0}+\frac{2}{K_0^2}+\sum_{c=1}^{K_0-1}\Big(\frac1{K_0^2}+\frac{2}{K_0^2-c(K_0-c)}\Big)\bigg]+O(1/\kappa),
 \label{eq:finiteK}
\end{equation}
where $K_0=K-h$ is the momentum of the letters. For $K_0\to\infty$ the sum becomes an integral and
\begin{equation}
 \frac{M_1^2}{\U}=\kappa+1+2\int_0^1\!\frac{dx}{1-x+x^2}+O(1/\kappa)=\kappa+1+\frac{4\pi}{3\sqrt3}+O(1/\kappa).
 \label{eq:M1large}
\end{equation}
The constant is $3.4184$. Table~\ref{tab:spectrum} gives $M_1^2/\U-\kappa=3.568$, $3.497$ and $3.451$ at $\kappa=10$, $20$ and $50$, which approaches it roughly as $1.6/\kappa$.

\subsection{The lightest gluinoball}
\label{sec:lglu}

\begin{figure}
\centering
\begin{tikzpicture}
\begin{semilogxaxis}[width=.68\textwidth,height=6.4cm,xlabel={$\kappa$},ylabel={$M^2/(\nu^2\,\U)-\kappa$},xmin=0.9,xmax=260,ymin=0.8,ymax=4.6,tick label style={font=\small},label style={font=\small}]
\addplot[black,dashed,thick,domain=0.9:260]{3.41840};
\addplot[cA,thick,mark=*,mark size=1.4pt] table[x=k,y=m]{dat/large1.dat};
\addplot[only marks,cB,mark=square*,mark size=1.4pt] table[x=k,y=m]{dat/large0.dat};
\addplot[only marks,cB,mark=diamond,mark size=2.4pt,thick] table[x=k,y=m]{dat/eff.dat};
\addplot[cB,thick,domain=16:260,samples=60]{3.41840-4*pi^2/x};
\node[font=\footnotesize,anchor=north west] at (axis cs:1,3.40) {$1+4\pi/(3\sqrt3)$};
\node[font=\footnotesize,cA,anchor=south west] at (axis cs:4,3.85) {meson, $\nu=1$};
\node[font=\footnotesize,cB,anchor=north] at (axis cs:2.6,1.45) {gluinoball, $\nu=2$};
\node[font=\footnotesize,cB,anchor=west] at (axis cs:22,1.55) {eq.~(\ref*{eq:binding})};
\end{semilogxaxis}
\end{tikzpicture}
\caption{Approach to the large-$\kappa$ limit. A state made of $\nu$ massive multiplets has $M^2\to\nu^2\kappa\,\U$. The circles and squares are full solutions, and the diamonds solve the two-body equation with its full kernel.}
\label{fig:large}
\end{figure}
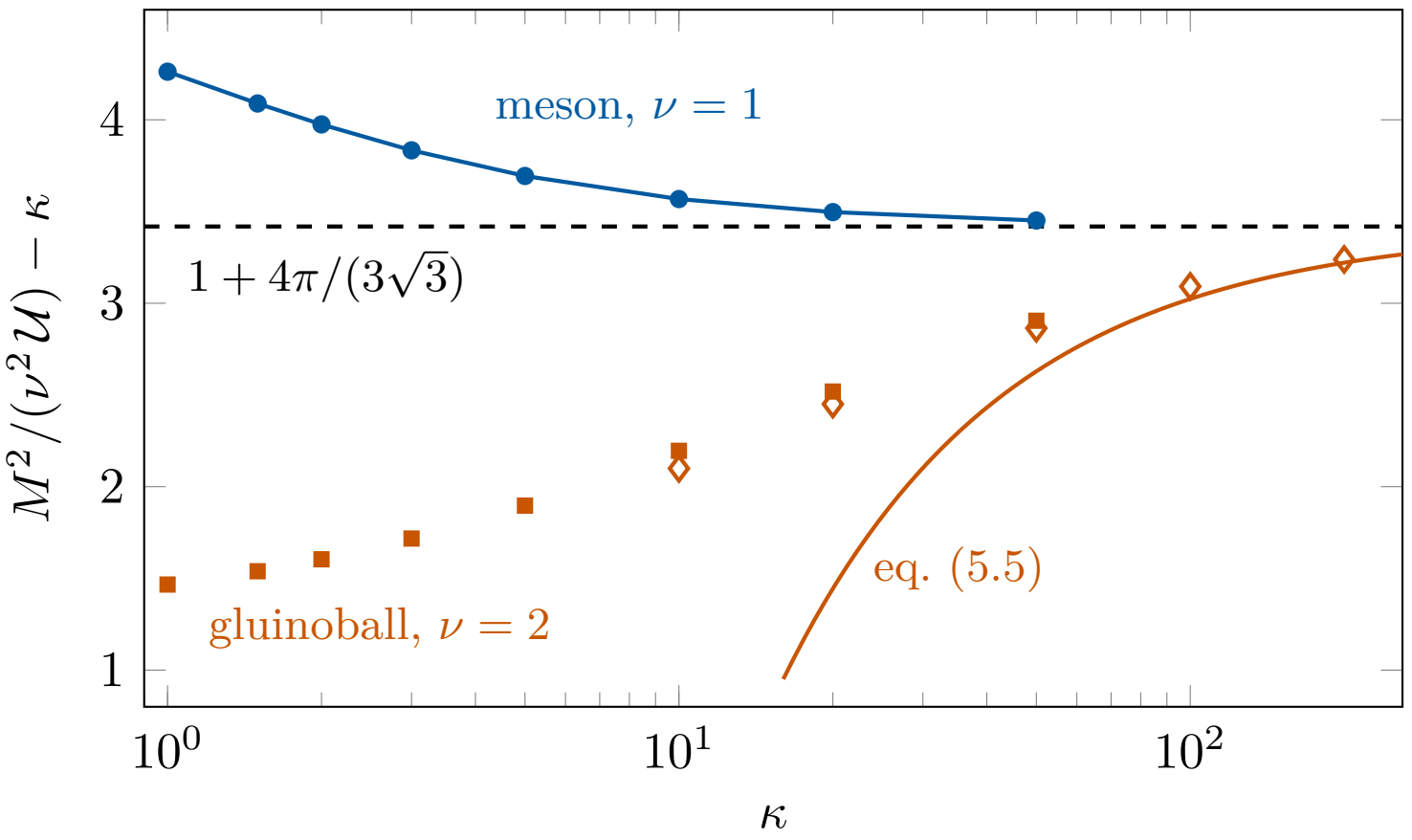

Let $x$ be the momentum fraction of one of the two multiplets. The effective equation at order $\kappa^0$ is
\begin{equation}
 \Big[\frac{\kappa}{x(1-x)}+4c_1\Big]\phi(x)+\int_0^1\!dx'\,V(x,x')\phi(x')=\frac{M^2}{\U}\phi(x)
 \label{eq:twobody}
\end{equation}
near threshold, with $c_1=1+4\pi/(3\sqrt3)$. The kernel $V$ is the limit of $K^2$ times the matrix between two-letter words (appendix~\ref{app:large}). The self-energy is the one of eq.~\eqref{eq:M1large}, so the continuum starts at $4M_1^2$. The kernel is attractive. We derive it in closed form in appendix~\ref{app:large}, and at threshold it is
\begin{equation}
 V(\tfrac12,\tfrac12)=-16 .
\end{equation}
At large $\kappa$ the wave function is concentrated within $|x-\frac12|\sim\pi/\kappa$, and only this value matters. With $x=\frac12+y$ the equation becomes that of a $\delta$-function potential, $(16\kappa y^2+\varepsilon)\phi=16\int\phi$, with one bound state,
\begin{equation}
 4M_1^2-M_0^2=\varepsilon\,\U\simeq\frac{16\pi^2}{\kappa}\,\U .
 \label{eq:binding}
\end{equation}
The corrections vanish for $\kappa\to\infty$ but are large. The two-body equation with its full kernel gives $0.70$, $0.83$, $0.91$, $0.96$ and $0.98$ of the binding term in eq.~\eqref{eq:binding} at $\kappa=50$, $100$, $200$, $400$ and $800$. The approach to $1$ is of order $\ln\kappa/\kappa$. Our full solution at $\kappa=50$ has $0.69(2)$. The two-body equation does not contain all terms of relative order $1/\kappa$, so its agreement with the full solution at $\kappa=50$ does not test the corrections. Figure~\ref{fig:large} shows the comparison.

\subsection{Excited mesons}
\label{sec:lexc}

Mesons with two letters interact on one side only. For $C=-$ the contact term is $-8$ and the state is bound by $4\pi^2\U/\kappa$. For $C=+$ the two letters also mix with a single letter. This reduces the contact term to $-8/3$ and the binding to $4\pi^2\U/(9\kappa)$.

\section{Dependence on the adjoint mass}
\label{sec:mass}

We write $\delta=\mu-1-\kappa$ and $m_s^2=(1+\kappa)\,\U$. Then
\begin{equation}
 P(\mu)=-\Q^2+\delta\,\Omega,\qquad \Omega=\sum_{n>0}\frac1n\,\psi_{ij}(-n)\psi_{ji}(n),
\end{equation}
and $\Omega$ multiplies a word by $\sum1/n$ over its letters $\psi_n$. We diagonalize $P(\mu)$ separately for bosons and fermions.

\subsection{Splitting relation}
\label{sec:split}

The theory has a second supercharge,
\begin{equation}
 G=\frac1{\sqrt{N+k}}\sum_n\psi_{ij}(n)\Big[J_{ji}(-n)+\frac13\sum_l\psi_{jp}(l)\psi_{pi}(-n-l)\Big],
 \label{eq:G}
\end{equation}
with $G=G^\dagger$ and
\begin{equation}
 G^2=K_G,\qquad \{G,\Q\}=0,\qquad [\Omega,G]=-\frac{\Q}{\sqrt{1+\kappa}} .
 \label{eq:alg}
\end{equation}
Here $K_G=K$ in the gluinoball block and $K_G=K-h+1/(1+\kappa)$ in the meson block (appendix~\ref{app:susy}). For $\kappa=0$ this is the algebra of ref.~\cite{Boorstein:1993nd}. The operator $\Gamma=G\Q$ is Hermitian, commutes with $\Q^2$ and obeys $\Gamma^2=-K_G\Q^2$. Since $G$ maps bosons to fermions and is invertible, the fermionic spectrum is that of
\begin{equation}
 G^{-1}P(\mu)\,G=-\Q^2+\delta\Big(\Omega-\frac{\Gamma}{K_G\sqrt{1+\kappa}}\Big)
 \label{eq:iso}
\end{equation}
on bosonic states. The two sectors differ only by the term with $\Gamma$, which is diagonal in the supersymmetric eigenstates. It contributes at first order in $\delta$ and not at second order. For an isolated multiplet with $P=P_0$ at $\delta=0$ this gives
\begin{equation}
 P_F-P_B=\frac{s\,\delta}{\sqrt{1+\kappa}}\sqrt{\frac{P_0}{K_G}}+O(\delta^3),\qquad s=\pm1,
 \label{eq:splitK}
\end{equation}
where $-s$ is the sign of $\Gamma$ on the boson. In the continuum limit, with $M$ the mass at $m=m_s$,
\begin{equation}
 M_F^2-M_B^2=s\,\frac{M}{m_s}\,(m^2-m_s^2)+O\big((m^2-m_s^2)^3\big),
 \label{eq:split}
\end{equation}
or $M_F-M_B=s\,(m-m_s)$ to first order. Up to the sign, the splitting equals the change of the adjoint mass, whatever the matter content. For $\kappa=0$ eq.~\eqref{eq:split}, including the absence of a second-order term, is the result of ref.~\cite{Boorstein:1993nd}. Isolated means that $|\delta|$ is small compared with the distance to the next level with the same $C$, since $\Omega$ mixes degenerate levels with opposite signs of $\Gamma$. In the blocks with $p\geq2$ the levels are degenerate, and the relation applies to each meson in eq.~\eqref{eq:additive} separately. Equation~\eqref{eq:splitK} holds at every resolution, which we confirmed for 106 levels (appendix~\ref{app:checks}).

All states in table~\ref{tab:spectrum} for which we determined the sign have $s=+$, so near $m_s$ the fermion is heavier for $m>m_s$ and lighter for $m<m_s$. Higher multiplets have both signs. At $\kappa=1$ and $K=10$ the first five gluinoball multiplets have $s=+,-,+,+,-$.

\begin{table}
\centering
\caption{Squared masses in units of $\U$ of the lightest $C=+$ meson and gluinoball at $\kappa=1$ against the adjoint mass $\mu=m^2/\U$. The supersymmetric point is $\mu=2$, with the values of table~\ref{tab:spectrum}. The limit $\mu\to\infty$ is massless adjoint QCD$_2$. The ratio $R=(M_F-M_B)/(m-m_s)$ is formed at equal $K$ and then extrapolated.}
\label{tab:mass}
\small\begin{tabular}{ccccccc}
\toprule
 & \multicolumn{3}{c}{meson} & \multicolumn{3}{c}{gluinoball}\\ \cmidrule(lr){2-4}\cmidrule(lr){5-7}
$\mu$ & $M_B^2/\U$ & $M_F^2/\U$ & $R$ & $M_B^2/\U$ & $M_F^2/\U$ & $R$\\ \midrule
0.5 & 4.048(18) & 2.069(16) & 0.812(4) & 6.70(12) & 4.655(61) & 0.614(9) \\
1 & 4.827(11) & 3.271(10) & 0.938(1) & 8.792(42) & 6.775(33) & 0.875(2) \\
1.5 & 5.113(7) & 4.307(7) & 0.981(1) & 9.520(31) & 8.425(24) & 0.965(1) \\
2 & 5.262(8) & 5.262(8) & -- & 9.866(24) & 9.866(24) & -- \\
3 & 5.406(6) & 7.013(7) & 1.017(1) & 10.169(18) & 12.351(20) & 1.024(1) \\
4 & 5.479(6) & 8.644(7) & 1.023(1) & 10.316(17) & 14.565(21) & 1.032(1) \\
6 & 5.553(6) & 11.698(8) & 1.027(1) & 10.461(17) & 18.546(23) & 1.036(1) \\
8 & 5.591(6) & 14.582(8) & 1.028(1) & 10.535(18) & 22.183(26) & 1.035(1) \\
12 & 5.630(6) & 20.061(11) & 1.027(1) & 10.609(20) & 28.885(34) & 1.033(1) \\
20 & 5.661(7) & 30.394(17) & 1.025(1) & 10.670(21) & 41.111(57) & 1.029(1) \\
$\infty$ & 5.711(7) & -- & -- & 10.768(22) & -- & -- \\
\bottomrule
\end{tabular}
\end{table}

\begin{figure}
\centering
\begin{tikzpicture}
\begin{axis}[width=.70\textwidth,height=7cm,xlabel={$\mu=m^2/\U$},ylabel={$M^2/\U$},xmin=0,xmax=6,ymin=0,ymax=19,tick label style={font=\small},label style={font=\small}]
\addplot[cA,dashed,domain=0:6]{5.711};
\addplot[cB,dashed,domain=0:6]{10.768};
\addplot[black!60,dotted,thick] coordinates {(2,0) (2,19)};
\addplot[cA,thick,mark=*,mark size=1.3pt] table[x=x,y=m]{dat/mumB.dat};
\addplot[cA,thick,mark=o,mark size=1.5pt] table[x=x,y=m]{dat/mumF.dat};
\addplot[cB,thick,mark=square*,mark size=1.3pt] table[x=x,y=m]{dat/mugB.dat};
\addplot[cB,thick,mark=square,mark size=1.5pt] table[x=x,y=m]{dat/mugF.dat};
\node[font=\footnotesize,cA,anchor=north] at (axis cs:4.9,5.35) {meson, boson};
\node[font=\footnotesize,cA,anchor=north west] at (axis cs:4.15,8.7) {meson, fermion};
\node[font=\footnotesize,cB,anchor=south east] at (axis cs:5.12,10.8) {gluinoball, boson};
\node[font=\footnotesize,cB,anchor=south east] at (axis cs:4.35,15.1) {gluinoball, fermion};
\node[font=\footnotesize,black!70,anchor=south west] at (axis cs:2.02,0.2) {$m=m_s$};
\end{axis}
\end{tikzpicture}
\caption{Lightest meson and gluinoball multiplets at $\kappa=1$ against the adjoint mass. Dashed lines are the bosonic masses for $m\to\infty$, where $\psi$ decouples. Lines connect the points.}
\label{fig:mass}
\end{figure}
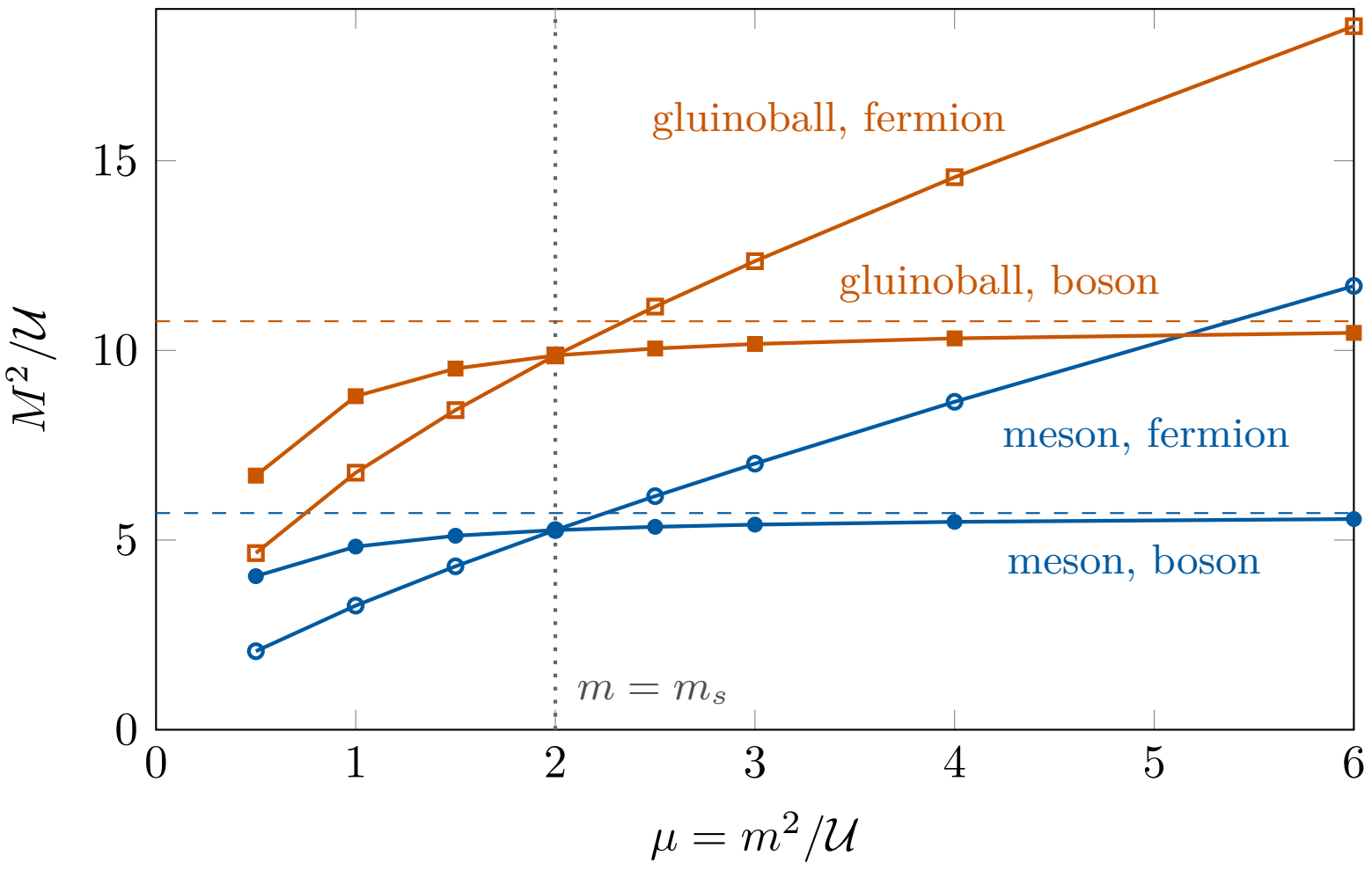

\subsection{Mass dependence at \texorpdfstring{$\kappa=1$}{kappa = 1}}
\label{sec:mdep}

Table~\ref{tab:mass} and figure~\ref{fig:mass} show the lightest multiplets at $\kappa=1$. For $\kappa>0$ and $m\to\infty$ the fermions become heavy with $\psi$, and the bosons approach the spectrum of QCD$_2$ with only the massless matter, which is generated by the currents. At $\kappa=1$ this is massless adjoint QCD$_2$, with $M^2/\U=5.711(7)$ and $10.768(22)$ for the two lightest states, in agreement with the values $5.72$ and $10.77$ of ref.~\cite{Boorstein:1993nd}. For the meson at $\kappa=0$ the limit is the 't~Hooft model with massless quarks. We obtain $5.882(7)$ for the lowest massive $C=+$ meson, and a direct solution of the 't~Hooft equation gives $5.8817$.

Between $m_s$ and $m\to\infty$ the bosonic masses grow only by about $9\%$ in $M^2$, while the fermions follow $m$. The ratio $R=(M_F-M_B)/(m-m_s)$ equals $1$ at $m_s$ and tends to $1$ for $m\to\infty$. In between it stays below $1.04$ at $\kappa=1$. At $K\simeq10$ it lies between $1.00$ and $1.06$ for six values $0\leq\kappa\leq10$ and three masses up to $2.8\,m_s$. For the lightest gluinoball at $\kappa=0$, ref.~\cite{Boorstein:1993nd} found that $M_F^2-M_B^2$ is linear in $m^2$ at all masses, within an accuracy of $2$--$3\%$. At $\kappa=1$ the linear form fails at large $m$. For $\mu=8$ it gives $13.3\,\U$, and the splitting is $11.6\,\U$.

Below $m_s$ the masses decrease faster. At $m=0$ the interaction contains only $J^{\rm tot}$, whose level is $N+k$, and its primaries are massless. At $\kappa=1$ both blocks contain such states, so the masses in table~\ref{tab:mass} vanish for $m\to0$. The endpoint exponent of $\psi$ then goes to zero and the convergence in $K$ is slow. We do not quote masses for $\mu<0.5$.

\subsection{Large \texorpdfstring{$\kappa$}{kappa} at fixed \texorpdfstring{$m^2/m_s^2$}{mass ratio}}
\label{sec:mlarge}

We take $\kappa\to\infty$ at fixed $r=\mu/\kappa$. The masses of $\psi$ and of the current boson are then different at leading order. The lightest meson contains one of them, and (appendix~\ref{app:large})
\begin{align}
 \frac{M_F^2}{\U}&=\mu+2r\int_0^1\!\frac{dx}{1-x+rx^2}+O(1/\kappa),\label{eq:MFr}\\
 \frac{M_B^2}{\U}&=\kappa+\frac{2\pi}{\sqrt3}-\int_0^1\!\frac{x(1-x)\,dx}{r-x(1-x)}+O(1/\kappa).\label{eq:MBr}
\end{align}
Equation~\eqref{eq:MBr} requires $r>\frac14$. For smaller $r$ the current boson decays into two $\psi$. At $\mu=1+\kappa$ both expressions reduce to eq.~\eqref{eq:M1large}. At $r=1$ the difference $M_F^2-M_B^2$ and its first two derivatives with respect to $r$ agree with eq.~\eqref{eq:split} at orders $\kappa$ and $\kappa^0$. For $r\to\infty$ eq.~\eqref{eq:MBr} gives $M_B^2/\U=\kappa+2\pi/\sqrt3$ for QCD$_2$ with massless matter of large level. In the gluinoball block two bosons compete. For $r>1$ the lightest one consists of two currents and for $r<1$ of two $\psi$. In each case it is lighter than the lightest fermion, which is $\psi J$ for $r>\frac14$. At large $\kappa$ the lightest gluinoball boson therefore changes its composition close to $m_s$, and $R$ becomes negative below $m_s$. At $K=10$ and $m^2=m_s^2/2$ we find $R=0.88$, $0.57$ and $-0.44$ for $\kappa=1$, $3$ and $10$.

For $r>1$ the binding of the two currents follows from eq.~\eqref{eq:twobody} with the constant of eq.~\eqref{eq:MBr} in place of $c_1$. We show in appendix~\ref{app:large} that the kernel at order $\kappa^0$ does not depend on $r$ and that its value at threshold is again $-16$. With $M_0$ and $M_1$ the masses of the lightest bosons,
\begin{equation}
 4M_1^2-M_0^2\simeq\frac{16\pi^2}\kappa\,\U\qquad(m\geq m_s),
 \label{eq:bindr}
\end{equation}
at leading order, including the theory without $\psi$. At order $\kappa^0$ the adjoint fermion changes the mass of a current boson, but not the force between two of them. For the theory without $\psi$, ref.~\cite{Armoni:2000uw} found a continuum of two free bosons at leading order for $N_f\gg N$. The bound state is an effect of the next order.

\subsection{Ratio of the lightest masses}
\label{sec:ratio}

\begin{table}
\centering
\caption{Squared masses in units of $\U$ of the lightest $C=+$ meson and gluinoball without $\psi$, and the ratio $M_0/M_1$ of the lightest bosons without $\psi$ and at the supersymmetric point.}
\label{tab:ratio}
\small\begin{tabular}{lcccc}
\toprule
& \multicolumn{3}{c}{without $\psi$} & $m=m_s$\\ \cmidrule(lr){2-4}\cmidrule(lr){5-5}
$\kappa$ & $M_1^2$ & $M_0^2$ & $M_0/M_1$ & $M_0/M_1$\\ \midrule
0.1 & 5.766(3) & 6.393(5) & 1.053(1) & 1.052(4) \\
0.2 & 5.687(5) & 6.897(8) & 1.101(2) & 1.100(4) \\
0.5 & 5.596(8) & 8.378(16) & 1.224(2) & 1.221(2) \\
1 & 5.711(7) & 10.768(22) & 1.373(3) & 1.369(3) \\
2 & 6.336(4) & 15.377(24) & 1.558(2) & 1.553(2) \\
3 & 7.153(3) & 19.851(22) & 1.666(2) & 1.662(2) \\
5 & 8.974(1) & 28.58(12) & 1.785(4) & 1.781(2) \\
10 & 13.814(1) & 49.753(33) & 1.898(1) & 1.896(1) \\
20 & 23.725(2) & 91.002(33) & 1.959(1) & 1.958(1) \\
50 & 53.668(5) & 212.493(41) & 1.990(1) & 1.990(1) \\
\bottomrule
\end{tabular}
\end{table}

\begin{figure}
\centering
\begin{tikzpicture}
\begin{semilogxaxis}[width=.68\textwidth,height=5.6cm,ylabel={$M_0/M_1$},xmin=0.015,xmax=70,ymin=0.95,ymax=2.05,tick label style={font=\small},label style={font=\small},xtick={0.01,0.1,1,10},xticklabels={}]
\addplot[black!60,dashed,forget plot,domain=0.015:70]{2};
\addplot[black!60,dashed,forget plot,domain=0.015:70]{1};
\addplot[cB,thick,mark=square*,mark size=1.4pt] table[x=k,y=r]{dat/ratsus.dat};
\addplot[only marks,cA,mark=o,mark size=3pt,thick] table[x=k,y=r]{dat/ratinf.dat};
\node[font=\footnotesize,cB,anchor=west] at (axis cs:0.02,1.80) {filled squares: $m=m_s$};
\node[font=\footnotesize,cA,anchor=west] at (axis cs:0.02,1.70) {open circles: without $\psi$};
\end{semilogxaxis}
\begin{semilogxaxis}[yshift=-3.0cm,width=.68\textwidth,height=4.2cm,xlabel={$\kappa$},ylabel={change (\%)},xmin=0.015,xmax=70,ymin=-0.1,ymax=0.4,tick label style={font=\small},label style={font=\small},xtick={0.01,0.1,1,10},xticklabels={0.01,0.1,1,10},ytick={0,0.2,0.4}]
\addplot[black!60,dashed,domain=0.015:70]{0};
\addplot[only marks,cA,mark=o,mark size=2pt,thick,error bars/.cd,y dir=both,y explicit] table[x=k,y=d,y error=e]{dat/ratdiff.dat};
\end{semilogxaxis}
\end{tikzpicture}
\caption{Top: ratio of the masses of the lightest gluinoball and the lightest meson (bosons) at the supersymmetric point and without the adjoint fermion. The dashed lines are the limits for $\kappa\to0^+$ and $\kappa\to\infty$. Bottom: relative change of the ratio from $m=m_s$ to $m\to\infty$ for $\kappa\leq5$, extrapolated as one quantity.}
\label{fig:ratio}
\end{figure}
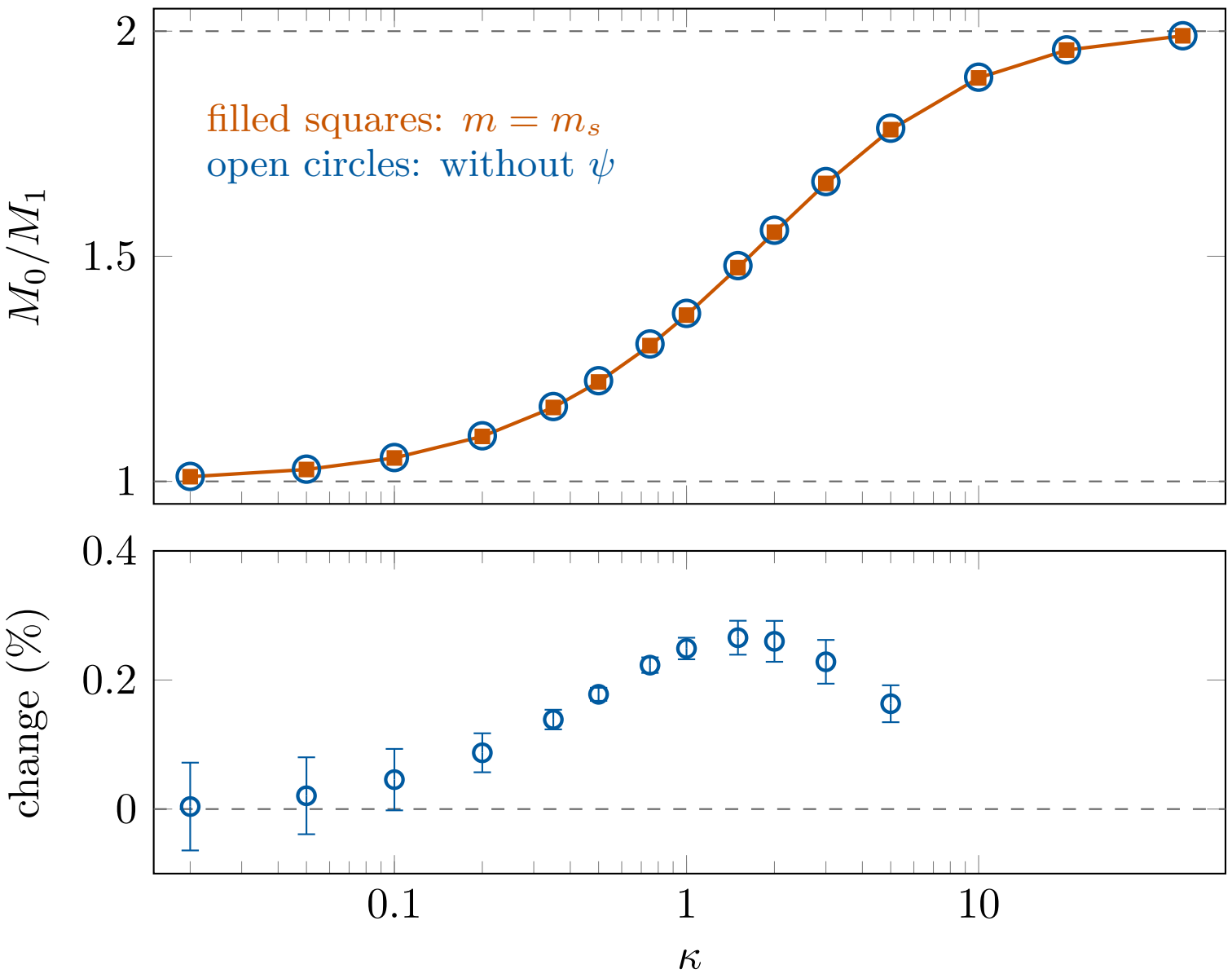

Table~\ref{tab:ratio} lists the lightest masses of the theory without $\psi$. Results for some of these masses were obtained in refs.~\cite{Trittmann:2000uj,Trittmann:2001dk}. An equation for two currents that neglects states with more currents gives $M_0^2/\U=6.91$ and $10.86$ at $\kappa=0.2$ and $1$~\cite{Armoni:2000uw}, which is larger than our values by $0.2\%$ and $0.9\%$.

From $m=m_s$ to $m\to\infty$, $M_1^2$ grows by $14\%$ at $\kappa=0.1$, by $9\%$ at $\kappa=1$ and by $3\%$ at $\kappa=5$. For the lightest gluinoball the growth is nearly the same, and $M_0/M_1$ changes much less. The finite-$K$ effects in the two theories are similar. We therefore form the relative change of $M_0/M_1$ at equal $K_0$ and extrapolate it as one quantity. It is $0.18(1)\%$, $0.25(2)\%$, $0.26(3)\%$ and $0.16(3)\%$ at $\kappa=0.5$, $1$, $2$ and $5$, and the central estimates stay below $0.3\%$ for all $\kappa$ in the lower panel of figure~\ref{fig:ratio}. Individual fits reach $0.306\%$ at $\kappa=2$. Most of it occurs close to $m_s$. At $\kappa=1$, table~\ref{tab:mass} gives $M_0/M_1=1.3693$, $1.3715$, $1.3722$ and $1.3731$ at $\mu=2$, $3$, $4$ and $\infty$. For $m<m_s$ the ratio falls faster, to $1.35$ at $\mu=1$ and $1.29$ at $\mu=0.5$.

At both ends of the range of $\kappa$ the leading terms do not depend on $m$. The argument that leads to eq.~\eqref{eq:limit} does not use supersymmetry. The gluinoballs without quarks are heavier than the lightest meson at all masses that we computed, $0.01\leq\mu\leq40$, and they decouple for $m\to\infty$. Hence $M_0/M_1\to1$ for $\kappa\to0^+$ also away from $m_s$. The slope is also nearly the same for all $m\geq m_s$. We find
\begin{equation}
 \frac{M_0}{M_1}=1+b\,\kappa+\dots,\qquad b=0.550(1),\ 0.553(2),\ 0.554(3)
\end{equation}
at $\mu=1$, $2$ and $\infty$, where $\mu=1$ is the supersymmetric point for $\kappa\to0$. For $\kappa\to\infty$, eq.~\eqref{eq:bindr} gives
\begin{equation}
 \frac{M_0}{M_1}=2-\frac{4\pi^2}{\kappa^2}+\dots
 \label{eq:ratio}
\end{equation}
for every fixed $m^2/m_s^2\geq1$. The next term depends on $m$ through the constant in eq.~\eqref{eq:MBr}. We have no explanation for the small size of the change at intermediate $\kappa$.

\section{Conclusions}

The supersymmetric spectrum of QCD$_2$ with an adjoint fermion and massless matter is, in the planar limit, a function of the single parameter $\kappa=k/N$. Two blocks of the current algebra, mesons and gluinoballs, determine all massive states other than baryons. The lightest gluinoball changes discontinuously at $\kappa=0$ and interpolates between one and two meson masses as $\kappa$ grows, and the large-$\kappa$ end is a weakly coupled theory of one massive adjoint multiplet with calculable masses.

Near the supersymmetric mass the splitting of each isolated multiplet is fixed, up to a sign, by its mass and by $m_s$, with corrections of third order. This holds for every $\kappa$ and is a sharp test for other methods, since it needs no knowledge of the wave functions. Between $m=m_s$ and $m\to\infty$ our central estimates for the lightest bosonic mass ratio differ by at most about $0.3\%$ at the sampled positive $\kappa$, although $M_1^2$ itself changes by up to $14\%$. The leading terms at small and large $\kappa$ do not depend on $m$. An explanation at intermediate $\kappa$ would be of interest. The masses at $\kappa=1$ can serve as targets for lattice Hamiltonian~\cite{Dempsey:2023fvm,Dempsey:2024alw} and bootstrap~\cite{Guerrieri:2026ztr} studies of theories with two adjoint fermions~\cite{Damia:2024kyt}.

\acknowledgments
W.S. acknowledges support from Moduli Science Limited. The numerical code was prepared with the AI assistant under the direction of the author, who is responsible for the content.
\paragraph{Code availability.} The programs, the scripts that produce all tables and figures, and their output are included as ancillary files of the arXiv version of this paper.

\appendix

\section{Planar action of the supercharge}
\label{app:rules}

A word $X_1\cdots X_L$ stands for the ordered product of creation operators with neighboring color indices contracted. It is normalized by $N^{-1/2}$ per $\psi$ and $N^{-1}$ per $J$. We write $\psi_m$, $J_m$ for $\psi(-m)$, $J(-m)$ with $m\geq1$, $\sigma$ for $(-1)$ to the number of $\psi$ to the left of the letters that change, and $w(a,b)=1/a+1/b-1/(a+b)$. In the appendices $m$, $m'$ and $m_i$ denote mode numbers unless they appear as $m^2$ or $m_s$.

\paragraph{Commutators.} Equations~\eqref{eq:km} and \eqref{eq:Q} give
\begin{align}
 \sqrt N\{\Q,\psi_{ij}(-m)\}&=\frac1mJ_{ij}(-m)+\sum_{a+b=-m}\Big(\frac1m+\frac1a+\frac1b\Big)\psi_{il}(a)\psi_{lj}(b),\label{c1}\\
 \sqrt N[\Q,J_{ij}(-m)]&=-k\,\psi_{ij}(-m)\nonumber\\
 &\quad+\sum_{n\neq0}\frac1n\Big[\psi_{il}(n)J_{lj}(-m-n)-J_{il}(-m-n)\psi_{lj}(n)\Big],\label{c2}
\end{align}
with $a,b\neq0$. We commute $\Q$ through the word from the left. An operator with positive mode number moves to the right until it is contracted. A contraction contributes at leading order if it closes an index loop, which requires that the two operators are neighbors in color.

\paragraph{Rules.} The result is a sum over positions of
\begin{align}
 \psi_n&\to-\sigma\sum_{c=1}^{n-1}w(c,n-c)\,\psi_c\psi_{n-c},\label{r1}\\
 \psi_a\psi_b&\to\sigma\,w(a,b)\,\psi_{a+b},\label{r2}\\
 \psi_n&\to\frac{\sigma}{n}J_n,\qquad J_m\psi_n\to-\frac{\sigma}{n}J_{m+n},\label{r3}\\
 J_n&\to\sigma\sum_{x=1}^{n-1}\frac1x\,J_{n-x}\psi_x,\label{r4}\\
 J_{m_1}\cdots J_{m_t}&\to-\sigma\sum_{x=\max(1,S_{t-1})}^{S_t-1}\frac1x\,\psi_xJ_{S_t-x}-\sigma\kappa\,\frac{m_t}{S_t}\,\psi_{S_t},\label{r5}
\end{align}
where $S_t=m_1+\cdots+m_t$, $S_0=0$, and eq.~\eqref{r5} holds for every $t\geq1$. The origin of each rule is as follows.

The sum in eq.~\eqref{c1} with $a,b<0$ gives eq.~\eqref{r1}. With $a<0<b$, $\psi_{lj}(b)$ is contracted with the next letter if this is $\psi_b$, which gives a factor $N$ and eq.~\eqref{r2}. The first term of eq.~\eqref{c1} is the first rule in eq.~\eqref{r3}.

In the last term of eq.~\eqref{c2}, $n>0$ allows a contraction of $\psi_{lj}(n)$ with the next letter if this is $\psi_n$, which gives the second rule in eq.~\eqref{r3}. The values $-m<n<0$ give eq.~\eqref{r4} with $x=-n$.

The other term in the sum of eq.~\eqref{c2} with $n=-x<0$ creates $\psi_x$ in the place of $J_m$, followed by $J_{lj}(x-m)$. For $x<m$ this is a creation operator, and eq.~\eqref{r5} with $t=1$ follows. For $u=x-m\geq0$ it moves to the right through the adjacent currents with
\begin{equation}
 J_{lj}(u)\,J_{jp}(-m')\to N J_{lp}(u-m')+Nk\,u\,\delta_{u,m'}\delta_{lp} .
 \label{chain}
\end{equation}
It becomes a creation operator if $u<m'$, a number if $u=m'$, and continues to the next current if $u>m'$. After $t$ currents this is eq.~\eqref{r5}. The central term of eq.~\eqref{c2} is the last term of eq.~\eqref{r5} for $t=1$. The chain ends at the first $\psi$, which commutes with $J$.

\paragraph{Mesons.} The zero mode $J(0)$ acts on the color indices of the primary and gives $N$ at the right end of the word and $-N$ at the left end. This adds $J_{m_1}\cdots J_{m_t}\to-(\sigma/S_t)\psi_{S_t}$ when $J_{m_t}$ is the last letter of the word, and $J_n\to-(1/n)\psi_n$ when $J_n$ is the first.

\paragraph{Gluinoballs.} Two groups of currents separated by a $\psi$ are not neighbors in color and commute at leading order. The order within a group matters. We therefore write a closed word that contains $\psi$ with a $\psi$ as its first letter, so that no group is split by the ends. Any $\psi$ can be chosen, with a factor $-1$ for each $\psi$ moved past another $\psi$. A word that equals minus one of its own rotations vanishes, and so does a trace of one letter. Equations~\eqref{r1}--\eqref{r5} apply to a word written in this way. Two neighbors separated by the ends are first brought together by a rotation, and $\sigma$ is counted in the rotated word. The words on the right-hand side are cyclic in the same sense and are rotated to begin with a $\psi$ without further terms. The commutator of a new $J_n$ with the last current of the word is already contained in the second rule of eq.~\eqref{r3}, applied across the ends. There is one exception. In a word $\tr\psi_n\cdots J_m$ with a single $\psi$, the annihilation operator $\psi(n)$ produced by $J_m$ has no letter to its right. The second rule in eq.~\eqref{r3} then does not apply to the pair $J_m\psi_n$.

\paragraph{Traces of currents.} A trace of two currents is symmetric. A trace of more currents is not cyclic. Moving $J_{m_1}$ to the end gives, for $L\geq3$,
\begin{align}
 \tr J_{m_1}\cdots J_{m_L}&=\tr J_{m_2}\cdots J_{m_L}J_{m_1}\nonumber\\
 &\quad+\tr J_{m_1+m_2}J_{m_3}\cdots J_{m_L}-\tr J_{m_2}\cdots J_{m_{L-1}}J_{m_L+m_1},
 \label{eq:cyc}
\end{align}
from the commutators with its two neighbors. When a $\psi$ is created inside such a trace and is not its last letter, the letters to its left must be moved behind the last letter $J_b$. Only the first letter $J_a$ of the trace is a neighbor of $J_b$, and the move adds minus the word in which $J_bJ_a$ is replaced by $J_{a+b}$.

Two further terms come from the first letter. For $n=-x$ with $x\geq m_1$ the last term of eq.~\eqref{c2} is $\frac1xJ_{il}(u)\psi_{lj}(-x)$ with $u=x-m_1\geq0$, and the index $i$ connects $J(u)$ to the last letter,
\begin{equation}
 J_{il}(u)\,J_{pi}(-m_L)\to-NJ_{pl}(u-m_L)+Nk\,u\,\delta_{u,m_L}\delta_{pl} .
\end{equation}
On its way $J(u)$ can also be absorbed by $J_{m_c}$ with $3\leq c<L$. This splits the trace into $\tr\psi_xJ_{m_2}\cdots J_{m_{c-1}}$ and $\tr J(u-m_c)J_{m_{c+1}}\cdots J_{m_L}$. By eq.~\eqref{chain} the second trace is a number at leading order if $u=m_c+\cdots+m_L$, proportional to $k\,m_L$. Together,
\begin{align}
 \tr J_{m_1}\cdots J_{m_L}&\to-\sum_{u=0}^{m_L-1}\frac1{m_1+u}\tr J_{m_2}\cdots J_{m_{L-1}}J_{m_L-u}\psi_{m_1+u}\nonumber\\
 &\quad+\kappa\sum_{c=3}^{L}\frac{m_L}{x_c}\tr\psi_{x_c}J_{m_2}\cdots J_{m_{c-1}},
 \label{eq:extra}
\end{align}
with $x_c=m_1+m_c+\cdots+m_L$. For $L=2$ only the first line is present. The complete action on traces of currents respects eq.~\eqref{eq:cyc}, which we verified for all words with $K\leq6$ and arbitrary $\kappa$. At $\kappa=0$ closed words that contain currents have zero norm and drop out. In the bosonic sector we use eq.~\eqref{eq:cyc} to express every trace of currents by one representative of each cyclic class, the rotation for which the sequence $(m_1,\dots,m_L)$ is largest in lexicographic order.

\section{Supercharges and Hamiltonian}
\label{app:susy}

The operator $G$ in eq.~\eqref{eq:G} is the zero mode of the supercurrent of the super current algebra formed by $\psi$ and $J^{\rm tot}$, whose level is $N+k$. It obeys
\begin{equation}
 \{G,\psi_{ij}(n)\}=\frac{J^{\rm tot}_{ij}(n)}{\sqrt{N+k}},\qquad [G,J^{\rm tot}_{ij}(n)]=-n\sqrt{N+k}\;\psi_{ij}(n),
 \label{eq:sKM}
\end{equation}
and $G^2$ is the sum of the momentum of $\psi$ and the Sugawara operator $L_0$ of $J$. In the vacuum block this is $K$. The primary of the meson block is in the adjoint representation and has Sugawara weight $N/(N+k)=1/(1+\kappa)$, so that $G^2=K-h+1/(1+\kappa)$. The zero mode $\psi(0)$ cancels in $\Q$. In $G$ it appears in $\tr\psi(0)J^{\rm tot}(0)$, where $J^{\rm tot}$ is taken without $\psi(0)$, and in $\frac13\tr\psi(0)^3$. The first term vanishes on color singlets. The second anticommutes with all other terms and its square is a constant. We drop both, and $G\ket0=0$ then fixes the constant in $G^2$.

Since $[\Omega,\psi(n)]=-\psi(n)/n$, the commutator with $\Omega$ multiplies a product of three modes $\psi(n_i)$ by $-\sum1/n_i$. For $\sum n_i=0$ one has $(\sum1/n_i)^2=\sum1/n_i^2$. This gives
\begin{equation}
 [\Omega,G]=-\frac{\Q}{\sqrt{1+\kappa}},\qquad [\Omega,\Q]=-\Theta,\qquad \Theta=\frac1{\sqrt N}\sum_{n\neq0}\frac1{n^2}\,\psi_{ij}(n)J^{\rm tot}_{ji}(-n) .
\end{equation}
The operator $\Omega$ conserves momentum and commutes with $G^2$. The commutator of $\Omega$ with $G^2=K_G$ gives $\{G,\Q\}=0$, and a second commutator gives $-\Q^2=\frac12\sqrt{1+\kappa}\,\{G,\Theta\}$. With eq.~\eqref{eq:sKM},
\begin{equation}
 -\Q^2=\frac1{2N}\sum_{n\neq0}\Big[\frac1{n^2}J^{\rm tot}_{ij}(n)J^{\rm tot}_{ji}(-n)-\frac{N+k}n\,\psi_{ij}(n)\psi_{ji}(-n)\Big].
\end{equation}
In the absence of $\psi(0)$ the commutator $[J^{\rm tot}_{ij}(n),J^{\rm tot}_{ji}(-n)]$ is $2N\psi_{ij}(-n)\psi_{ji}(n)$ plus a constant, and normal ordering gives $P(1+\kappa)$ of eq.~\eqref{eq:Pmu}. The total constant vanishes because $\Q$ annihilates the vacuum. For $\kappa=0$ the argument is that of ref.~\cite{Boorstein:1993nd}.

\section{Expansion at large \texorpdfstring{$\kappa$}{kappa}}
\label{app:large}

In this appendix $K$ denotes the momentum of the letters, called $K_0$ in section~\ref{sec:large}.

\paragraph{Amplitudes.} At large $\kappa$ a normalized current is $J_n/\sqrt{\kappa n}$. To leading order $P(\mu)$ multiplies $\psi_n$ by $\mu/n$ and $J_n$ by $\kappa/n$. The cubic terms follow from eq.~\eqref{eq:Pmu}, or from the rules of appendix~\ref{app:rules}. With $n=a+b$ they are, at leading order in $\kappa$ for normalized words,
\begin{align}
 \psi_n&\to\sum_{a+b=n}\frac1{b^2}\big(J_b\psi_a-\psi_aJ_b\big),\nonumber\\
 J_n&\to\sum_{a+b=n}\Big[\Big(\frac1{a^2}-\frac1{b^2}\Big)J_aJ_b+\frac\kappa n\,\psi_a\psi_b\Big],\nonumber\\
 \psi_aJ_b&\to-\frac\kappa b\,\psi_n,\qquad J_b\psi_a\to\frac\kappa b\,\psi_n,\nonumber\\
 J_aJ_b&\to-\kappa\Big(\frac1b-\frac b{n^2}\Big)J_n,\qquad \psi_a\psi_b\to\frac1{n^2}J_n .
 \label{eq:amp}
\end{align}
The exchange of a current with momentum $e$ between neighbors gives
\begin{equation}
 \psi_aJ_b\to-\frac1{e^2}\psi_{a+e}J_{b-e},\qquad J_b\psi_a\to-\frac1{e^2}J_{b-e}\psi_{a+e},\qquad J_b\psi_a\to-\frac1{e^2}J_{b+e}\psi_{a-e},
 \label{eq:exch}
\end{equation}
and no term $\psi_aJ_b\to\psi_{a-e}J_{b+e}$. We compared eqs.~\eqref{eq:amp} and \eqref{eq:exch} at leading order in $\kappa$ with the rules of appendix~\ref{app:rules} in exact arithmetic, without exception. The difference between the two orders arises because the current that is created must be moved past $J_b$ in one of them.

\paragraph{One multiplet.} The diagonal elements of $P(\mu)$ for the open words $\psi_K$ and $J_K$ are
\begin{equation}
 \frac\mu K+\frac1{K^2}+\sum_{n<K}\frac2{n^2},\qquad \frac\kappa K+\frac2{K^2}+\sum_{n<K}\frac1{n^2} .
\end{equation}
We add the second-order contributions from eq.~\eqref{eq:amp} with $r=\mu/\kappa$. For $\psi_K$ the intermediate words are $\psi_aJ_b$ and $J_b\psi_a$, with the energy difference $\kappa(r/a+1/b-r/K)$. For $J_K$ they are $J_aJ_b$, with $\kappa(1/a+1/b-1/K)$, and $\psi_a\psi_b$, with $\kappa(r/a+r/b-1/K)$. The infrared-singular terms cancel in both cases, and
\begin{align}
 P_F&=\frac\mu K+\frac1{K^2}+\sum_{a+b=K}\frac{2r}{Ka+rb^2},\label{eq:PF}\\
 P_B&=\frac\kappa K+\frac2{K^2}+\sum_{a+b=K}\Big[\frac3{K^2-ab}-\frac{ab}{K^2(rK^2-ab)}\Big],\label{eq:PB}
\end{align}
up to relative order $1/\kappa$. At $\mu=1+\kappa$ both reduce to eq.~\eqref{eq:finiteK}, and for $K\to\infty$ they give eqs.~\eqref{eq:MFr} and \eqref{eq:MBr}. For $\kappa=2\times10^5$, $K=5$ and $9$ and five values $0.4\leq r\leq8$ the full program agrees with $(K+h)P$ from eqs.~\eqref{eq:PF} and \eqref{eq:PB} to $10^{-5}$.

\paragraph{Two multiplets.} We set $\mu=1+\kappa$. In the fermionic sector the two-letter closed words are $\tr\psi_cJ_d$ with $c+d=K$. We compute the effective matrix $V$ between them at order $\kappa^0$ from eq.~\eqref{eq:exch} and from all three-letter intermediate words. The energy in the denominators is that of the bound state, which is $P=4\kappa/K$ at leading order. The words are not orthogonal, so $V$ is not symmetric. The kernel in eq.~\eqref{eq:twobody} is $V(c'/K,c/K)=\lim K^2V_{c'c}$ for $K\to\infty$, where $c$ belongs to the initial and $c'$ to the final word.

Consider $c=d=K/2$ and a final word $\tr\psi_{c'}J_{d'}$ with $e=|c'-c|>0$. In all cases below the energy denominator is $\kappa D$ with
\begin{equation}
 D=\frac1e+\frac1{c_<}-\frac1c=\frac\rho{c\,c_<e},\qquad \rho=c^2-cc_<+c_<^2,
\end{equation}
and $c_<=c-e$ is the smaller of $c'$ and $d'$.

For $c'>c$ one has $c_<=d'$. The exchange \eqref{eq:exch} acts on both sides of $\psi_c$ and gives $-2/e^2$. In the first intermediate process $J_d$ splits into $J_{d'}J_e$ and $\psi_c$ absorbs $J_e$. In the second $\psi_c$ emits $J_{d'}$ and absorbs $J_d$ on the other side. Each occurs in two mirror images, and
\begin{equation}
 V_{c'c}=-\frac2{e^2}+\frac2D\Big[\frac1e\Big(\frac1{e^2}-\frac1{d'^2}\Big)+\frac1{c\,d'^2}\Big]=-\frac4\rho .
 \label{eq:Vup}
\end{equation}

For $c'<c$ one has $c_<=c'$. The exchange acts on one side and gives $-1/e^2$. In the first process $\psi_c$ emits $J_e$ on either side, and $J_e$ and $J_d$ merge. In the second $J_d$ turns into $\psi_{c'}\psi_e$ or $\psi_e\psi_{c'}$, and $\psi_e$ and $\psi_c$ merge into $J_{d'}$. The sum is
\begin{equation}
 V_{c'c}=-\frac1{e^2}+\frac1D\Big[\frac1{e^2}\Big(\frac1e-\frac1c+\frac{c-e}{d'^2}\Big)-\frac2{c\,d'^2}\Big]=-\frac{2(c+c')}{d'\rho} .
 \label{eq:Vdown}
\end{equation}
Both expressions give $K^2V\to-16$ for $c'\to c$.

For general $c$ the same processes have different energy denominators. We define $e=|c'-c|$ and $E(n_1,n_2,n_3)=1/n_1+1/n_2+1/n_3-4/K$. Then
\begin{align}
 V_{c'c}&=X-\frac2{e^2}+\frac{2}{e\,E(c,d',e)}\bigg(\frac1{e^2}-\frac1{d'^2}\bigg)\quad(c'>c),\nonumber\\
 V_{c'c}&=X-\frac1{e^2}+\frac{d-e}{e^2E(c',e,d)}\bigg(\frac1{ed}+\frac1{d'^2}\bigg)\quad(c'<c),\label{eq:Vgen}
\end{align}
where
\begin{equation}
 X=\begin{cases}\displaystyle\frac2{d\,d'^2E(c-d',d,d')}&(c'>d),\\[2ex] 0&(c'=d),\\ \displaystyle-\frac2{d\,d'^2E(c,c',d-c')}&(c'<d).\end{cases}
\end{equation}
This agrees with the rules of appendix~\ref{app:rules} in exact arithmetic for all 572 off-diagonal elements with $K\leq13$. Close to threshold the terms absent at $c=K/2$ add $-32\,(c-K/2)^2/(Ke)$ to $K^2V_{c'c}$ for $c'>c$, and half of this for $c'<c$. Summed over the momentum, these terms grow as $\ln K$ and cancel against the self-energy of the two letters away from threshold. They vanish at threshold and do not affect the leading binding term. At $c=K/2$ the self-energy of each letter is that of one multiplet of momentum $K/2$, and the diagonal element multiplied by $K$ tends to $4c_1$. For $K=12$ and $\kappa=10^5$ the effective matrix gives $M_0^2/\U-4\kappa=12.30269$ and the full program $12.30279$. The difference scales as $1/\kappa$.

\paragraph{Two currents.} At fixed $r>1$ the lightest words of the bosonic sector are $\tr J_cJ_d$. The exchange between neighbors is
\begin{equation}
 J_aJ_b\to-\Big(\frac1{e^2}-\frac1{(a+e)^2}\Big)J_{a+e}J_{b-e}
\end{equation}
with $e>0$, and there is no term $J_{a-e}J_{b+e}$. Consider $c=d=K/2$ and a final word with $c'=c-e$ and $d'=c+e$. The exchange acts on both sides. Alone it gives the equation for two currents of ref.~\cite{Armoni:2000uw}, where $\int\phi=0$ is assumed. The bound state found here has $\int\phi\neq0$. Words of three currents contribute to $V$ at the same order in $\kappa$. In this process one of the currents splits into $J_{c'}$ and $J_e$, in either order, and $J_e$ merges with the other current. The denominator is $\kappa D$ as above with $c_<=c'$. The two orders give traces of three currents that differ by two-current words when they are expressed by the representatives of appendix~\ref{app:rules} with eq.~\eqref{eq:cyc}. The net contribution of these words is proportional to the energy difference $\kappa(1/c'+1/d'-2/c)=2\kappa e^2/(cc'd')$ between the final and the initial word. The sum is
\begin{align}
 V_{c'c}&=-2\Big(\frac1{e^2}-\frac1{d'^2}\Big)+\frac2D\Big(\frac1{e^2}-\frac1{c'^2}\Big)\Big[\frac{c'}{ce}+\frac{c'}{d'^2}-\frac{2e^2}{cc'd'}\Big]\nonumber\\
 &=-\frac{4c^2(3c'-c)}{c'^2d'\rho} .
 \label{eq:VJJ}
\end{align}
Another choice of representatives changes $V$ by terms proportional to the same energy difference, which vanish at threshold. The words with $c'$ and $d'$ exchanged are identical. The kernel in eq.~\eqref{eq:twobody}, which acts on symmetric functions $\phi$ of both orderings, is therefore half of $K^2V_{c'c}$. Since $K^2V_{c'c}\to-32$ for $c'\to c$, its value at threshold is $-16$.

The fermion does not change this value. A current can turn into $\psi_a\psi_b$ and back, which contributes to the diagonal elements only and is contained in eq.~\eqref{eq:PB}. The words $\tr\psi_a\psi_b$ are reached from $\tr J_cJ_d$ with an amplitude of order $\kappa^0$. For $r>1$ their energy differs from that of the two currents at order $\kappa$, so they contribute at relative order $1/\kappa$. For $r=1$ the energies are equal. The word $\tr\psi_a\psi_b$ is antisymmetric, and the amplitude is regular and vanishes linearly in $a-b$ for $c=d$. The mixing therefore does not affect the leading binding term. The contact term $-16$ is thus the same as in the fermionic sector, as supersymmetry requires.

We verified these statements in exact arithmetic. Equation~\eqref{eq:VJJ} holds for all $190$ elements with even $K\leq40$. The $696$ off-diagonal elements that we computed at $m^2/m_s^2=1$, $\frac54$, $\frac32$, $2$, $3$ and $10$, with $K\leq14$, equal those without $\psi$. For $K=12$ and $\kappa=10^5$ the effective matrix without $\psi$ gives $M_0^2/\U-4\kappa=13.12092$ and the full program $13.12103$.

\paragraph{Continuum limit at large $\kappa$.} The wave function is narrow for large $\kappa$, and $M_0^2(K)$ alternates with the parity of $K$. The difference between the full program and the two-body problem at the same $K$ is smooth. We extrapolate this difference from $K\leq14$ and add the two-body result, which we solve for $K\leq192$. This gives the values of $M_0^2$ for $\kappa\geq10$ in table~\ref{tab:spectrum}. At $\kappa=3$ and $5$ the same procedure gives $18.880(22)$ and $27.593(19)$, in agreement with the direct extrapolation. Without $\psi$ we use $K\leq16$ for the difference, separately for even and odd $K$, and $K\leq48$ for the two-body problem.

\paragraph{Two-letter mesons.} For open words the intermediate states are words of three letters and the single letter $\psi_K$. At $c=d=K/2$ and $c'\to c$ the three-letter words and the direct term give $K^2V\to-8$ for $\psi_cJ_d\to\psi_{c'}J_{d'}$ and $0$ for $\psi_cJ_d\to J_{c'}\psi_{d'}$. The single letter adds $\pm\frac83$, since eq.~\eqref{eq:amp} gives $-2\kappa/K$ for $\psi_cJ_d\to\psi_K$ and $\mp4/K^2$ for the emission, and the energy difference is $3\kappa/K$. The contact terms are therefore $-\frac{16}3$ and $-\frac83$, or $-8$ for $C=-$ and $-\frac83$ for $C=+$. At finite $K$ the two lowest levels are split by $\frac{16}3(K+h)/K^2$, which is $0.7083$ for $K=8$ and $h=\frac12$. The full program gives $0.7084$ at $\kappa=10^5$.

\section{Checks and extrapolation}
\label{app:checks}

\paragraph{Comparison with fermionic bases.} At $\kappa=0$ and $\kappa=1$ we compared the spectrum with an independent program that uses fermion oscillators only, with an adjoint $\chi$ as the massless matter. All levels computed in both programs, 36 at $\kappa=0$ with $K\leq13$ and 59 at $\kappa=1$ with $K\leq11$, agree to a relative accuracy of $2\times10^{-7}$, including the values of $C$. An example is the lightest gluinoball at $\kappa=1$, $K=11$, with $M^2/\U=9.69174818$ in both. Levels of the fermionic program that are absent from the vacuum block obey eq.~\eqref{eq:additive}. The level $19.4196885$ at $\kappa=1$ and $K=5$ equals the sum for two mesons with $K_1=K_2=\frac52$ to all digits shown.

\paragraph{Test without built-in supersymmetry.} With antiperiodic $\psi$ and the Hamiltonian in place of $\Q^2$, bosons have even and fermions odd resolution in units of $\frac12$, and supersymmetry can only emerge for $K\to\infty$. We applied this formulation to one and to two massless adjoint flavors. The extrapolated masses of the lightest boson and fermion with odd $\chi$ number cross at $\mu=2.001$ for $\kappa=1$ and at $\mu=3.005$ for $\kappa=2$, in agreement with $\mu=1+\kappa$. These values come from linear interpolation between $\mu=1+\kappa\pm0.2$. For $\kappa=2$ and $\mu=3$ the extrapolated values of $M_1^2/\U$ are $5.983(5)$ for the boson and $5.990(16)$ for the fermion, compared with $5.975(5)$ in table~\ref{tab:spectrum}.

\paragraph{Other adjoint masses.} For $\kappa=0$ and $1$ and five values of $\mu$ away from $1+\kappa$, 160 levels of both sectors with $K\leq8$ agree with the independent fermionic program to a relative accuracy of $2\times10^{-9}$, including $C$. For $\mu\to\infty$ and $\kappa=1$ the levels agree at equal resolution with those of massless adjoint QCD$_2$ with antiperiodic $\psi$, to $10^{-9}$.

\paragraph{Splitting relation.} We tested eq.~\eqref{eq:splitK} with the differences between $\delta=\pm0.002$ for the five lowest levels in 24 cases with $K\leq10$ and $\kappa=0$, $0.5$, $1$ and $3$. We kept the 106 levels that are at least $0.2\,\U$ away from their neighbors and whose $C$ is determined. The slope agrees to $1.2\times10^{-4}$ or better. The deviations decrease as $\delta^2$, as expected from the terms of order $\delta^3$.

\paragraph{Published levels without $\psi$.} For $\mu\to\infty$ we compared with the published tables of refs.~\cite{Trittmann:2000uj,Trittmann:2001dk} at equal resolution. For gluinoballs with $3\leq K\leq12$ at $\kappa=1$ and $\kappa\to0$, and for mesons with $K\leq12+\frac12$ at $\kappa=1$, 43 levels agree within $2\times10^{-4}\,\U$. The slopes $d(M^2/\U)/d\kappa$ at $\kappa=0$ are $-1.33(8)$ for the lightest meson and $5.17(4)$ for the lightest gluinoball, compared with $-1.39$ and $5.19$ in ref.~\cite{Trittmann:2001dk} and $5.1$ for the latter in ref.~\cite{Engelhardt:2001me}. The minimum of the lightest meson mass is quoted at $N_f/N=\frac13$ in ref.~\cite{Trittmann:2001dk}. With the momentum defined as there, $K=12+1/(1+\kappa)$, we find $0.35$. The continuum limit is $0.53$.

\paragraph{Limit $\kappa\to0^+$.} For $\kappa=10^{-7}$ the three lowest gluinoball values of $P$ at $K=10$ are $0.49382237$, $1.13792012$ and $1.58504809$. The meson values at $\kappa=0$ are $0.49382232$, $1.13792001$ and $1.58504804$, in agreement with eq.~\eqref{eq:limit}. The lowest levels agree in the same way without $\psi$ and at nine values $0.01\leq\mu\leq40$ for $K=8$ and $10$. At these nine values $M^2$ of the lightest gluinoball without quarks is more than four times that of the lightest meson, for bosons and for fermions. We diagonalized the complete gluinoball matrix for $3\leq K\leq6$. It contains all meson levels, and the others are the gluinoball levels of $\kappa=0$ or sums of meson energies.

\paragraph{Extrapolation.} We solve $M^2(K)=a_0+\sum_ja_jK^{-\gamma_j}$ with two to four powers on the largest resolutions, and again without the largest one. The powers are $2\beta$, integers and, for $\kappa\geq1$, half-integers, where $\pi\beta\cot\pi\beta=1-\mu/2$, which is $(1-\kappa)/2$ at the supersymmetric point, is the condition for the endpoint exponent $\beta$ of $\psi$~\cite{tHooft:1974pnl}. At $\kappa=1$, where $2\beta=1$, we include a logarithm. For $\kappa\geq1$ the power $1$ is always present, as eq.~\eqref{eq:finiteK} requires. The central value is the median and the error is half of the full spread. Every choice of powers, used for all $\kappa$, gives a minimum of $M_1^2$. The minimum lies between $\kappa=0.32$ and $0.38$, and $M_1^2$ is there $0.10\,\U$ to $0.15\,\U$ smaller than at $\kappa=0$. It is also visible in the unextrapolated masses for $K\geq11$. For $\kappa>5$ the value of $M_0^2$ follows from the procedure in appendix~\ref{app:large}. The masses in table~\ref{tab:mass} are extrapolated in the same way from $K\leq13$ for gluinoballs and $K\leq13+\frac12$ for mesons, with $2\beta$ at the given $\mu$. For $\mu\to\infty$ we use integer and half-integer powers. The slope $b$ in section~\ref{sec:ratio} follows from $\kappa=0.002$ and $0.004$ at $6\leq K\leq12$. For gluinoballs with $\mu<2$ the errors also cover the difference from an independent extrapolation with the fermionic program and antiperiodic $\psi$, which gives $M_B^2/\U=6.82$ and $M_F^2/\U=4.72$ at $\mu=0.5$.

\bibliographystyle{JHEP}
\bibliography{jhep}
\end{document}